\documentclass[reprint, longbibliography, superscriptaddress, secnumarabic, amssymb, nobibnotes, aps, prl]{revtex4-1}

\usepackage{graphicx}
\usepackage{epstopdf}
\usepackage[T1]{fontenc}
\usepackage{amsbsy}
\usepackage{textcomp}
\usepackage{gensymb}
\usepackage[T1]{fontenc}
\usepackage{amsmath}
\usepackage{amssymb}
\usepackage{bbm}
\usepackage{braket}
\usepackage{xcolor}
\allowdisplaybreaks
\usepackage{graphicx}
\usepackage[colorlinks=true]{hyperref}  
\hypersetup{
    bookmarks=true,         
    unicode=false,          
    pdftoolbar=true,        
    pdfmenubar=true,        
    pdffitwindow=false,     
    pdfstartview={FitH},    
    pdftitle={Magnetic and Electronic Properties of ferromagnetic C15 Laves phases SmX$_{2}$ (X = Rh, Ir) with a Pyrochlore Lattice)},    
    pdfauthor={Pavan Kumar Meena},      
    pdfsubject={},   
    pdfcreator={},   
    pdfproducer={}, 
    pdfkeywords={} {} {}, 
    pdfnewwindow=true,      
    colorlinks=true,       
    linkcolor=blue, 
    citecolor=blue,        
    filecolor=magenta,      
    urlcolor=blue           
} 

\usepackage[normalem]{ulem}

\renewcommand{\approx}{\simeq}

\begin{document}

\title{\textrm{Magnetic and Electronic Properties of ferromagnetic C15 Laves phases SmX$_{2}$ (X = Rh, Ir) with a Pyrochlore Lattice}}

\author{Pavan Kumar Meena}
\affiliation{Faculty of Applied Physics and Mathematics and Advanced Materials Centre, Gdansk University of Technology, Narutowicza 11/12, Gdansk 80-233, Poland}

\author{Michał J. Winiarski}
\affiliation{Faculty of Applied Physics and Mathematics and Advanced Materials Centre, Gdansk University of Technology, Narutowicza 11/12, Gdansk 80-233, Poland}

\author{Marcin Łapiński}
\affiliation{Faculty of Applied Physics and Mathematics and Advanced Materials Centre, Gdansk University of Technology, Narutowicza 11/12, Gdansk 80-233, Poland}

\author{Andrzej P. Kądzielawa}
\affiliation{AGH University of Krakow, Faculty of Physics and Applied Computer Science, Aleja Mickiewicza 30, 30-059 Krakow, Poland}

\author{Robert J. Cava}
\affiliation{Department of Chemistry, Princeton University, Princeton, New Jersey 08544, USA}

\author{Bartlomiej Wiendlocha}
\affiliation{AGH University of Krakow, Faculty of Physics and Applied Computer Science, Aleja Mickiewicza 30, 30-059 Krakow, Poland}

\author{Tomasz Klimczuk}
\email{tomasz.klimczuk@pg.edu.pl}
\affiliation{Faculty of Applied Physics and Mathematics and Advanced Materials Centre, Gdansk University of Technology, Narutowicza 11/12, Gdansk 80-233, Poland}

\date{\today}

\begin{abstract}   
Rare-earth Laves-phase intermetallics provide an ideal platform for investigating the interplay of 4f-conduction electron magnetic interactions, crystal-field effects, and spin-orbit coupling. Here, we report the synthesis and combined experimental and first-principles investigation of the pyrochlore lattice structured Laves phases SmRh$_2$ and SmIr$_2$, which crystallize in the cubic $Fd\bar{3}m$ structure and feature a three-dimensional kagome-derived magnetic network. Both compounds exhibit bulk ferromagnetic ordering with Curie temperatures of T$_{C}$ = 21.3 K and 36.5 K, respectively, as confirmed by magnetization, heat-capacity, electrical resistivity, and Arrott-plot analyses. Above T$_{C}$, the magnetic susceptibility follows a modified Curie-Weiss law with positive Curie-Weiss temperatures and reduced effective magnetic moments consistent with Sm$^{3+}$, while the suppressed saturation magnetization reflects the combined influence of magnetic interactions, crystal-field effects, and spin-orbit coupling. Density functional theory calculations, benchmarked against X-ray photoelectron spectroscopy, accurately reproduce the electronic structure and magnetic moments using GGA+U approach, with U = 5.5 eV for SmRh$_{2}$ and 6.5 eV for SmIr$_{2}$ and an on-site Hund's exchange parameter J = 1.25 eV. The calculations reveal that the on-site Hund's exchange parameter J strongly controls the Sm magnetic moment through enhanced spin polarization, providing a consistent microscopic description of the electronic structure and ferromagnetism in these compounds.
\end{abstract}
\maketitle

\section{INTRODUCTION}
Intermetallic compounds formed by rare-earth (RE) and transition-metal (TM) elements provide an important platform for investigating correlated electron phenomena arising from the interplay between localized RE $4f$ moments and itinerant TM $d$ electrons \cite{buschow1979intermetallic}. The competition among magnetic interactions, crystal-field effects, and spin-orbit coupling (SOC) gives rise to diverse magnetic and electronic properties, including giant magnetostriction, magnetocaloric effects, and permanent magnetism \cite{clark1972giant, meng2016magnetic, dong2011magnetic}. In particular, the interplay between the Ruderman-Kittel-Kasuya-Yosida (RKKY) interaction, which mediates magnetic coupling between localized moments through conduction electrons, and the Kondo effect, which can screen localized moments through their coupling to conduction electrons, provides an important framework for understanding the diverse ground states and emergent properties observed in rare-earth intermetallics \cite{doniach1977kondo, stewart1984heavy, kumar1997competition}. Consequently, RE-TM intermetallics serve as model systems for exploring the coexistence of localized and itinerant magnetism.

Among them, $AB_2$ Laves phases constitute one of the largest families of intermetallic compounds, crystallizing in cubic C15 and hexagonal C14/C36 Frank-Kasper structures distinguished by different tetrahedrally close-packed stacking sequences \cite{compton1959laves,stein2004structure,stein2005structure}. Their structural versatility gives rise to diverse phenomena, including magnetic ordering, superconductivity, magnetostrictive effects, and magnetocaloric responses \cite{matthias1958ferromagnetic, nikitin2010giant,schoop2015dirac, xing2016superconductivity, liu2022study,shen2024ab2, stein2021laves, meena2024superconductivity}. The cubic C15 phase is particularly attractive due to the presence of the pyrochlore sublattice, a promising host for correlated electron behavior, nontrivial topology, as well as exotic magnetism.

\begin{figure*}
\centering
\includegraphics[width= 1.0\linewidth]{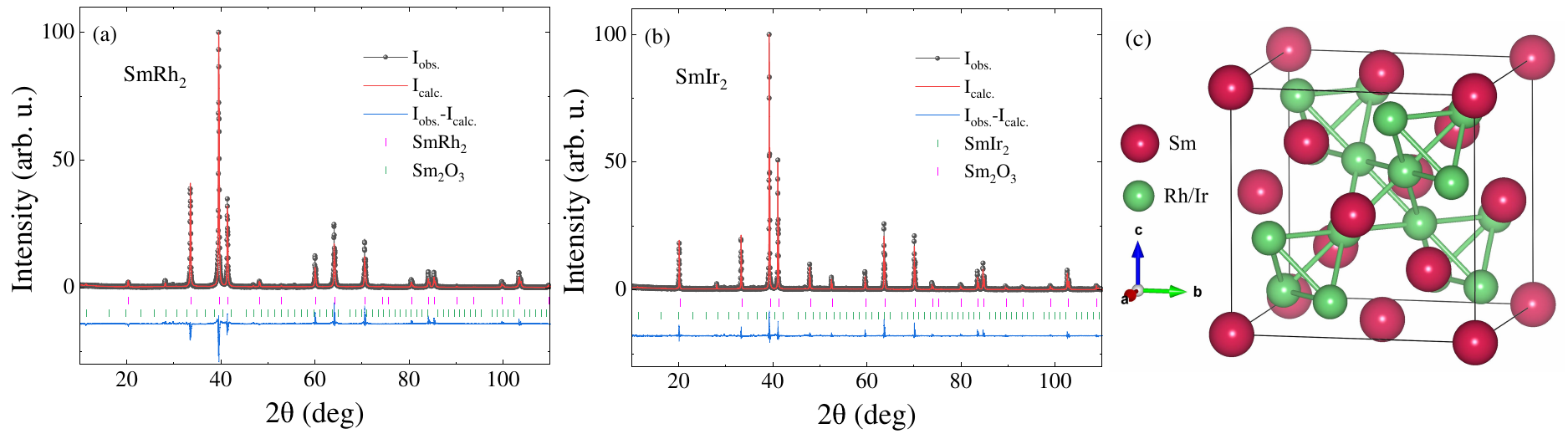}
\caption {\label{Fig1} Powder X-ray diffraction patterns of (a) SmRh$_{2}$ (b) SmIr$_{2}$. The experimental data are shown as points, while the solid red line represents the Rietveld refinement. The difference between the observed and calculated intensities is displayed beneath each pattern. Vertical tick marks indicate the expected Bragg peak positions corresponding to the respective hkl planes. The Sm$_2$O$_3$ phase was also included in the refinement to account for minor impurity peaks. Figure of merits: SmRh$_{2}$: R$_{exp}$=9.6, R$_{wp}$=21.8, R$_{p}$=16.6 and GoF=2.3; SmIr$_{2}$: R$_{exp}$=11.4, R$_{wp}$=16.3, R$_{p}$=12.26 and GoF=1.4. (c) Crystal structure of SmX$_{2}$ (X = Rh and Ir) compounds, illustrating their characteristic C15 Laves-phase structural framework, including the pyrochlore network of transition metal atoms.}
\end{figure*}

Rare-earth Laves phases generally exhibit local-moment paramagnetism at high temperatures followed by long-range magnetic order, with ordering temperatures often scaling with the de Gennes factor \cite{bozorth1959magnetization, de1962interactions, purwins1990magnetic}. Despite extensive interest in rare-earth-based C15 compounds exhibiting superconducting or magnetic behavior, systematic studies of their magnetic and electronic properties remain scarce \cite{omasa2024superconducting, omasa2020single, ozawa1995elastic, greidanus1983specific, krasnorussky2024study, tari1981magnetic, modder1998changes, willis1985unusual}. This motivates further investigations into their physical properties and the underlying microscopic mechanisms governing their behavior. Samarium is particularly unusual because the Sm$^{3+}$ ion possesses nearly compensating spin and orbital moments, a small Landé factor ($g_J=2/7$), and strong mixing between the $J=5/2$ ground state and the low-lying $J=7/2$ excited multiplet \cite{de1973effect, de1974influence, purwins1990magnetic, adachi1997evidence, adachi2001anisotropic}. These characteristics produce reduced magnetic moments that are highly sensitive to crystal-field interactions, magnetic interactions, and conduction-electron polarization, making Sm-based compounds valuable systems for understanding correlated $4f$ magnetism \cite{stewart1972paramagnetic, malik1974crystal, barla2005crystal, buschow1973moment}. The unique magnetic properties of Sm-based intermetallics also make them promising candidates for applications in spin-sensitive and magnetically compensated devices, particularly owing to their tunable magnetic moments and compensation behavior \cite{adachi1999separation, adachi1999ferromagnet, adachi2001zero, taylor2002temperature}.

Despite these distinctive properties, the detailed magnetic behavior of Sm-based intermetallics remains comparatively less explored, and their experimental characterization can be challenging. In particular, neutron-scattering studies of Sm-based compounds are experimentally demanding because of the strong thermal-neutron absorption of natural samarium, which arises predominantly from its $^{149}$Sm isotope  \cite{pospivsil2013complex}. Among these, cubic C15 Sm-based Laves phases containing 4$d$ and 5$d$ transition metals have received relatively little attention. The influence of the more spatially extended 4$d$ and 5$d$ orbitals, compared with 3$d$ orbitals, together with the progressively stronger spin-orbit coupling (SOC) from Rh to Ir, on their structural, electronic, and magnetic properties remains largely unexplored. 

In this study, we synthesized and investigated magnetic and electronic properties of the pyrochlore lattice structured Laves phases SmRh$_2$ and SmIr$_2$, using magnetization, heat-capacity, and transport measurements, x-ray photoelectron spectroscopy (XPS), and first-principles density-functional-theory calculations within the GGA+$U$ framework. We demonstrate that both compounds are ferromagnetic metals with reduced ordered moments arising from the competition between spin and orbital contributions of Sm $4f$ electrons and their magnetic coupling to Rh/Ir $d$ states. Comparison between SmRh$_2$ and SmIr$_2$ further reveals how the enhanced SOC of the 5$d$ Ir states modifies the electronic structure and magnetic response while preserving long-range ferromagnetic order.

\section{EXPERIMENTAL AND COMPUTATIONAL DETAILS}
Attempts to synthesize the target SmX$_{2}$ (X = Rh and Ir) compounds by arc-melting were unsuccessful. Therefore, we employed a two-step conventional solid-state synthesis method using high-purity elemental Sm (Thermo Scientific, 99.9 \% REO) and Rh/Ir (Onyxmet, 3N5) powders. Stoichiometric amounts of the powders were mixed, pressed into pellets, and wrapped in thin Ta foil. SmRh$_{2}$ was synthesized in an evacuated quartz ampoule at 850~\degree C, followed by annealing at 900~\degree C. Each process was carried out for 14 h, with the material thoroughly ground and pressed into pellets between successive steps. The synthesis of SmIr$_{2}$ requires higher temperatures, 1000~\degree C for the initial reaction and 1240~\degree C for the subsequent annealing step, and was therefore carried out in a high-vacuum high-temperature furnace. Due to the high reactivity of Sm, all sample preparation steps, including weighing, mixing, and pelletizing, were performed in an argon-filled glove box.

Powder x-ray diffraction (pXRD) measurements were performed at room temperature using a Bruker D2 Phaser diffractometer equipped with CuK$_{\alpha}$ radiation ($\lambda = 1.5406$ \AA) and a LynxEye-XE detector. The diffraction patterns were analyzed by full-profile Le Bail refinement using the Bruker DIFFRAC.SUITE TOPAS software package. Magnetic susceptibility, isothermal magnetization, heat capacity, and electrical resistivity measurements were carried out using a Dynacool Quantum Design Physical Property Measurement System (PPMS). Magnetization measurements were performed using the vibrating sample magnetometer (VSM) option of the Dynacool PPMS. Heat capacity was measured on small polished specimens using the standard two-$\tau$ relaxation technique. Electrical resistivity was measured using a conventional four-probe method, with thin platinum wires attached to polished, flat sample surfaces by spark welding to ensure low-resistance and mechanically robust electrical contacts.

High-resolution x-ray photoelectron spectroscopy (XPS) measurements of the valence-band region were recorded using a hemispherical XPS spectrometer (Argus, Omicron Nanotechnology). A MgK$_{\alpha}$ source operated at 15 kV and 300 W was used for excitation. The measurements were performed at room temperature under ultra-high-vacuum conditions with a base pressure below $1.1 \times 10^{-8}$ mbar. The results were calibrated to the C 1\textit{s} line at 285.0 eV.

\begin{figure*}
\centering
\includegraphics[width= 1.0\linewidth]{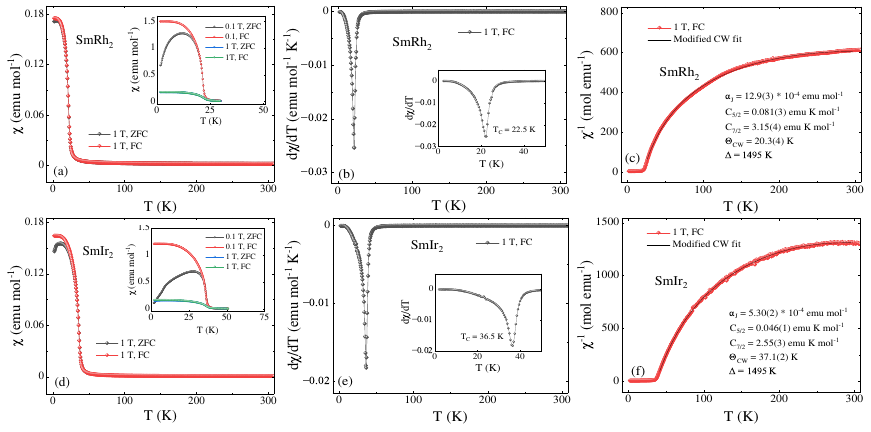}
	\caption{\label{Fig2} Panels (a) and (d): temperature-dependent magnetic susceptibility ($\chi$) measured under zero-field-cooled (ZFC) and field-cooled (FC) conditions at $\mu_{0}H$ = 1.0 T. The insets show the low-temperature ZFC and FC ($\chi$(T)) curves obtained at applied magnetic field of 0.1 T and 1 T. Panels (b) and (e): the temperature derivative of susceptibility, $d\chi / dT$ is presented only in the low-temperature region, with the transition temperature determined from the minimum of the derivative, as shown in the insets. Panels (c) and (f): The inverse susceptibility $\chi^{-1}$(T) as a function of temperature was fitted using two level modified Curie–Weiss equation. For details, see the main text.}
\end{figure*}

The electronic structure calculations were done out using the Augmented Plane Wave plus Local Orbitals method, as implemented in the {\sc WIEN2k} package \cite{Blaha2018WIEN2k,Blaha2020WIEN2k}. The Generalized Gradien Aprroximation (GGA) within the Perdew-Burke-Ernzerhof (PBE) exchange-correlation functional \cite{PBE}, toghter with the GGA+$U$ method, was used to account for the strong electronic interactions in the Sm 4f shell. Two double-counting correction schemes were considered, namely the self-interaction correction (SIC) scheme \cite{SIC_Anisimov} and the around-mean field (AMF) scheme \cite{AMF_Czyzyk}. The choice of the correction scheme, as well as the values of the Hubbard $U$ and Hund’s coupling $J$ parameters, was based on the best agreement between the calculated density of states and the XPS spectra, as well as the consistency of the calculated magnetic moments with the experimental values. Spin–orbit coupling was also included.

\section{RESULTS AND DISCUSSION}

\subsection{Structural Characterization}
The phase purity and crystal structures of SmX$_2$ (X = Rh, Ir) were characterized by room-temperature powder XRD. The measured patterns and corresponding Rietveld refinements [Fig.~\ref{Fig1}(a,b)] confirm that both compounds crystallize in the cubic non-symmorphic C15 Laves-phase structure (space group $Fd\bar{3}m$, No.~227; Pearson symbol cF24), with only minor Sm$_2$O$_3$ impurity. The Sm$_2$O$_3$ phase was included in the refinements as a secondary phase, yielding refined contents of approximately 1\% and 2.5\% for SmRh$_2$ and SmIr$_2$, respectively. The refined structural parameters further give lattice constants of $a = 7.5365(5)$ \AA\ with $V_{\mathrm{cell}} = 428.07(4)$ \AA$^{3}$ for SmRh$_2$, and $a = 7.5748(1)$ \AA\ with $V_{\mathrm{cell}} = 434.62(5)$ \AA$^{3}$ for SmIr$_2$. The refined lattice parameters and fit reliability factors are listed in the Supplemental Material (SM) \cite{suppl}. The larger lattice parameter of SmIr$_2$ reflects the larger atomic radius of Ir (5$d$) compared with Rh (4$d$). The lattice parameter of SmRh$_2$ is in good agreement with the value reported by Buschow \textit{et al.} \cite{buschow1973moment}. In contrast, no lattice parameter for bulk SmIr$_2$ has been reported to date. The only available structural information comes from the supplementary data accompanying a study of SmIr$_2$ nanoparticles \cite{zhang2023laves}.

The crystal structure which is shown in Fig.~\ref{Fig1}(c), Sm atoms occupy the Wyckoff $8a$ sites $(0,0,0)$, while Rh/Ir atoms occupy the Wyckoff $16d$ sites $(0.625,0.625,0.625)$, forming the characteristic three-dimensional C15 Laves-phase framework. This arrangement can be viewed as a pyrochlore-type network, in which the Rh/Ir atoms form a corner-sharing tetrahedral lattice. When projected along the appropriate crystallographic direction, the Rh/Ir sublattice gives rise to a two-dimensional kagome network.  

\subsection{Magnetic properties}
Figures \ref{Fig2}(a) and (d) show the temperature-dependent magnetic susceptibility, $\chi(T)$, of SmRh$_2$ and SmIr$_2$, respectively, measured under an applied field of 1 T in zero-field-cooled (ZFC) and field-cooled (FC) modes. Upon cooling below 50 K, a pronounced increase in $\chi(T)$ indicates the onset of ferromagnetic ordering. To examine the field dependence of the transition, additional ZFC and FC measurements were performed at 0.1 and 1 T [insets of Figs. \ref{Fig2}(a,d)]. The sharp increase in $\chi(T)$ below $T_{\mathrm{C}}$ at 0.1 T becomes progressively smeared at higher fields in both compounds. Furthermore, the corresponding temperature derivative, $d\chi/dT$ [Figs. \ref{Fig2}(b,e)], displays well-defined minima that identify the magnetic transition, yielding $T_{\mathrm{C}} = 22.5$ K for SmRh$_2$ and 36.5 K for SmIr$_2$. The lower ordering temperature of SmRh$_2$ relative to its 5$d$ analogue SmIr$_2$ is consistent with the previously reported $T_{\mathrm{C}}$ values, which are close to those determined in the present study \cite{amakai2013magnetic,buschow1973moment}. A clear bifurcation between the ZFC and FC magnetization curves is observed at low magnetic field (0.1 T) in both compounds, likely arising from domain-wall pinning associated with magnetocrystalline anisotropy, as commonly found in rare-earth intermetallic compounds \cite{krolak2022ferromagnetism}. At an applied field of 1 T, the ZFC and FC curves nearly overlap, indicating that the magnetization is close to saturation and that the magnetic domains are largely aligned with the applied field.

\begin{figure}[t]
\centering
\includegraphics[width= .8\linewidth]{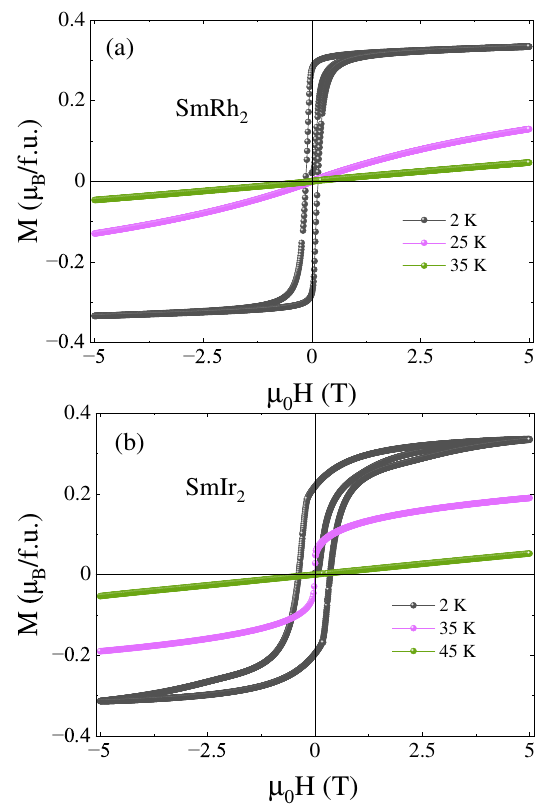}
	\caption{\label{Fig3} Isothermal magnetization M(H) measured between -5 and 5 T for (a) SmRh$_{2}$ and (b) SmIr$_{2}$ reveals clear hysteresis loops, confirming ferromagnetic ordering in both compounds. Both compounds exhibit low coercive fields, indicative of soft magnetic behavior, with SmIr$_{2}$ showing a larger coercive field than SmRh$_{2}$, The higher field required to approach saturation in SmIr$_2$ suggests a comparatively larger effective anisotropy field.}
\end{figure}

\begin{figure}[ht]
\centering
\includegraphics[width=.8\linewidth]{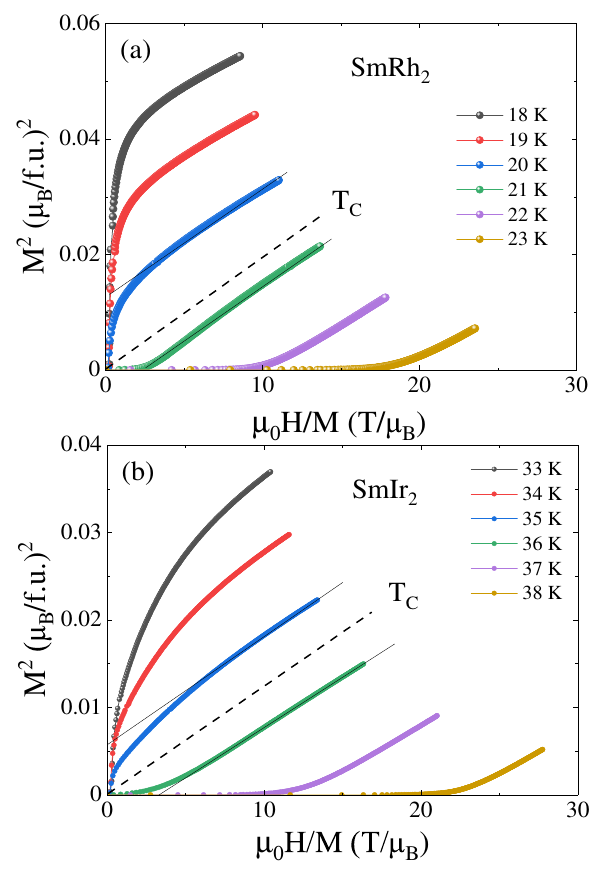}
\caption{\label{Fig4} Arrott plots constructed from isothermal $M(H)$ measurements performed in the temperature ranges of 18–23 K for (a) SmRh$_{2}$ and 33-38 K for (b) SmIr$_{2}$, respectively, used to determine the Curie temperatures.}
\end{figure}

The inverse magnetic susceptibility, $\chi^{-1}$, measured in an applied field of 1 T, is shown in Figs.~\ref{Fig2}(c) and \ref{Fig2}(f) for SmRh$_2$ and SmIr$_2$, respectively. Both compounds exhibit nonlinearity in the paramagnetic region (T > T$_C$), a characteristic feature of Sm-based compounds \cite{yazici2014investigation,sakai2011strong,nair2019field}. This behavior originates from the small energy separation between the Sm$^{3+}$ ground multiplet ($J=5/2$) and the first excited multiplet ($J=7/2$), resulting in significant thermal population of the excited state. Consequently, the susceptibility cannot be described by the conventional Curie-Weiss law and is instead analyzed using the modified expression \cite{arajs1960paramagnetic,litzbarski2024synthesis}:

\begin{equation}
    \chi(T)= \frac{N_A \sum_J \left[ \alpha_J + \frac{g^2 J(J+1)\mu_B^2}{3k_B (T-\Theta_{\mathrm{CW}})} \right](2J+1)e^{-\Delta_J/T}}{\sum_J (2J+1)e^{-\Delta_J/T}}
\end{equation}
where $\mu_B$, $N_A$, $k_B$, and $\Theta_{\mathrm{CW}}$ denote the Bohr magneton, Avogadro number, Boltzmann constant, and Curie-Weiss temperature, respectively, while $\alpha_J$ represents the Van Vleck contribution. Retaining only the $^{6}H_{5/2}$ ground multiplet and the $^{6}H_{7/2}$ first excited multiplet ($\Delta \approx 1495$ K) gives the corresponding two-multiplet form with explicit Boltzmann weighting and partition-function normalization. However in practice, we adopt the commonly used approximate expression \cite{kim2010magnetic}:

\begin{equation}
    \chi(T)= \frac{C_{5/2}}{T-\Theta_{\mathrm{CW}}} + \alpha_J + \frac{C_{7/2}}{T}\, e^{-\Delta/T}
\end{equation}
where the first term describes the Curie-Weiss response of the $^{6}H_{5/2}$ ground state, the third term accounts for the thermally activated $^{6}H_{7/2}$ contribution, and $\alpha_J$ represents the temperature-independent Van Vleck contribution. Here, the exchange correction for the excited-state contribution is neglected by approximating $T-\Theta_{\mathrm{CW}}\approx T$. Thus, this expression should be regarded as a phenomenological fitting form rather than an exact algebraic reduction of the full thermally weighted multiplet expression. The fits shown in Figs. \ref{Fig2}(c) and (f) yield four fitting parameters: $\Theta_{\mathrm{CW}}$, $\alpha_J$, and the Curie constants $C_{5/2}$ and $C_{7/2}$. The corresponding values are provided in the figures. The effective magnetic moment ($\mu_{eff}$) obtained from each Curie constant is calculated using the relation:
\begin{equation}
    \mu_{\text{eff}} = \left(\frac{3 C k_B}{\mu_B^2 N_A}\right)^{1/2}
\end{equation}
For Curie constants, C, expressed in cgs units (emu K mol$^{-1}$), this relation is approximately equivalent to $\mu_{\text{eff}} = \sqrt{8 C}$, with $\mu_{\text{eff}}$ expressed in $\mu_B$. The ground-state moments are $\mu_{\mathrm{eff}}(C_{5/2})=0.805~\mu_B$ for SmRh$_2$ and $0.607~\mu_B$ for SmIr$_2$, in reasonable agreement with the Hund's-rule value of $0.84~\mu_B$ for the Sm$^{3+}$ ($^6H_{5/2}$) ground multiplet \cite{jensen1991rare}. In contrast, the moments associated with the excited ($^6H_{7/2}$) multiplet, $5.02~\mu_B$ for SmRh$_2$ and $4.52~\mu_B$ for SmIr$_2$, are substantially larger than the corresponding free-ion value of $2.58~\mu_B$. The deviation in the effective moment associated with the higher multiplet may arise from the limited temperature range of our measurements. Measurements over an extended temperature range would be required to accurately capture the contribution from higher-lying multiplets. Furthermore, the positive values of $\theta_{\mathrm{CW}}$ indicate predominantly ferromagnetic interactions.

For comparison, the susceptibility data were also analyzed using the conventional modified Curie–Weiss expression, $\chi(T)=\chi_{0}+C/(T-\Theta_{\mathrm{CW}})$, where $\chi_{0}$ represents the temperature-independent contribution. The fits yield $\chi_{0}=0.0013(4)$ and $0.00058(4)$ emu mol$^{-1}$ Oe$^{-1}$ for SmRh$_2$ and SmIr$_2$, respectively. The corresponding Curie constants are $C = 0.074(9)$ and $0.040(2)$ emu K mol$^{-1}$ Oe$^{-1}$, with positive $\Theta_{\mathrm{CW}}=21.5(7)$ and $39.2(5)$ K. The effective moments calculated using the Curie constant ($C$) as $\mu_{\text{eff}} = \sqrt{8 C}$ (for C in cgs units of emu K mol$^{-1}$), are $ = 0.77(4)\mu_B$/f.u. for SmRh$_2$ and $0.56(5)~\mu_B$/f.u. for SmIr$_2$. These values are close to the expected Sm$^{3+}$ moment ($\sim0.80~\mu_B$/f.u.), reflecting the strong spin-orbital compensation in the $4f^5$ configuration. The agreement with the multiplet-based analysis further confirms the reliability of both approaches. The corresponding fits are presented in the SM \cite{suppl}.

To confirm the ferromagnetic ground state of SmRh$_2$ and SmIr$_2$, isothermal magnetization measurements $M(H)$ were performed at different temperatures [Fig.~\ref{Fig3}(a,b)]. The measurements were carried out at 2, 25, and 35 K for SmRh$_2$, and at 2, 35, and 45 K for SmIr$_2$. The presence of well-defined hysteresis loops and the approach toward saturation at high fields at low temperatures support ferromagnetic ordering in both compounds. The coercive fields are $H_{\mathrm{c}}$ = 145 and 359 mT for SmRh$_2$ and SmIr$_2$, respectively. Although SmIr$_2$ exhibits a larger coercive field, coercivity is an extrinsic property that can be influenced by domain-wall pinning and microstructural effects and therefore does not directly quantify the intrinsic magnetocrystalline anisotropy. Instead, the substantially higher magnetic field required to approach saturation in SmIr$_2$ suggests a comparatively larger effective anisotropy field. Since these measurements were performed on polycrystalline samples, the magnetization represents an average over different crystallographic orientations. The enhanced anisotropy in SmIr$_2$ may be related to the stronger spin--orbit coupling of Ir compared with Rh, although the present measurements do not allow the individual contributions of the transition-metal and Sm sublattices to be separated. The remanent magnetizations are $\mu_{\mathrm{R}}$ = 0.28 and 0.21 $\mu_{\mathrm{B}}$/f.u., while the magnetization at 5 T reaches 0.33 and 0.33 $\mu_{\mathrm{B}}$/f.u. for SmRh$_2$ and SmIr$_2$, respectively. These reduced moments compared with the free-ion value of Sm$^{3+}$ arise from the strong cancellation between spin and orbital contributions, along with crystal-field effects and $J$-multiplet mixing. In particular, admixture of the excited $^6$H$_{7/2}$ multiplet ($\sim1495$ K above the $^6$H$_{5/2}$ ground state) contributes to the magnetic response and suppresses the effective moment in Sm-based intermetallics \cite{malik1974crystal, kim2010magnetic}. Above the Curie temperatures, the hysteresis vanishes and the $M(H)$ curves become linear, consistent with paramagnetic behavior. The small saturation moments highlight the distinct magnetic character of Sm-based Laves phases compared with other rare-earth analogues.

Arrott plots for SmRh$_2$ and SmIr$_2$ are presented in Figs.~\ref{Fig4}(a) and (b), where the magnetic isotherms near the transition are plotted as $M^2$ versus $H/M$. Within mean-field theory, the isotherm corresponding to $T_{\mathrm{C}}$ should pass through the origin \cite{arrott1957criterion, arrott1967approximate, pramanik2009critical, yang2011spin, bos2006ferromagnetism}. The isotherms below 20 K for SmRh$_2$ and 35 K for SmIr$_2$ show deviations from linearity at low fields, likely due to magnetocrystalline anisotropy or metamagnetic contributions. In the high-field regime, the isotherms become nearly linear and parallel, as expected for ferromagnets near $T_{\mathrm{C}}$. The isotherms with linear extrapolations closest to the origin correspond to 20-21 K for SmRh$_2$ and 35-36 K for SmIr$_2$, indicating the respective Curie temperature ranges. Above these temperatures, the extrapolated intercepts become negative, consistent with the paramagnetic state. 

\begin{figure}
\centering
\includegraphics[width=0.85\linewidth]{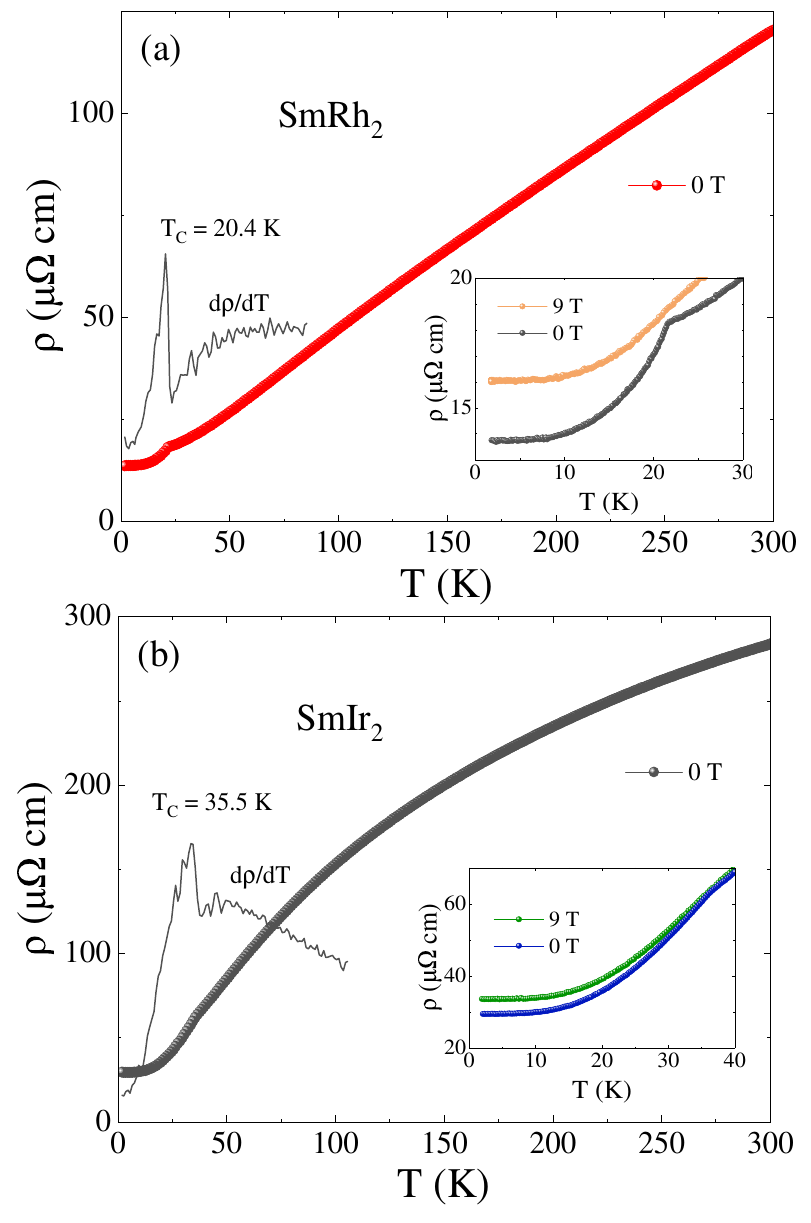}
\caption{\label{Fig5} Temperature dependence of the electrical resistivity of (a) SmRh$_{2}$ and (b) SmIr$_{2}$ measured at 0 T, showing metallic behavior with ferromagnetic transitions at 20.4 K and 35.5 K, respectively. These values were obtained from the maxima of $d\rho/dT$. The insets compare the low-temperature resistivity data measured at 0 and 9 T, highlighting a field-induced deviation below Curie temperature.}
\end{figure}

\begin{figure}[t]
\centering
\includegraphics[width= 0.95\linewidth]{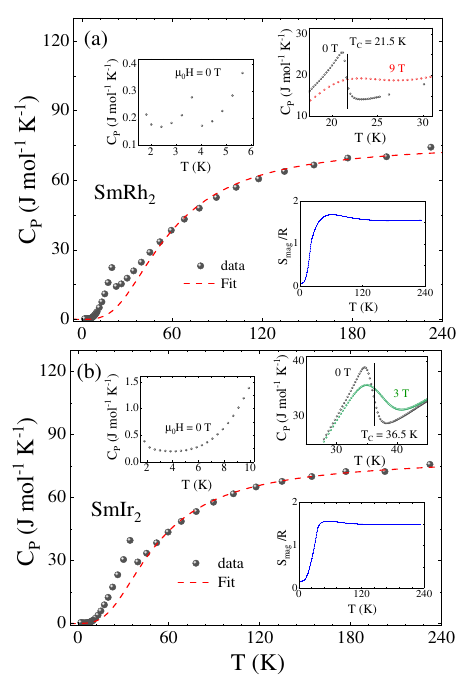}
	\caption{\label{Fig6} Temperature dependence specific heat $C_{p}$(T) of (a) SmRh$_{2}$ and (b) SmIr$_{2}$, measured between 1.9 and 240 K. The upper left insets show an enlarged view of the low-temperature region, revealing an upturn in $C_{p}$(T) attributed to a Schottky anomaly, likely originating from magnetic impurities or localized internal magnetic fields. The upper right insets display $C_{p}$(T) measured under different applied magnetic fields in the vicinity of the magnetic transition. The corresponding magnetic entropy are shown in the insets.}
\end{figure}

Figures~\ref{Fig5}(a) and (b) show the temperature dependence of the electrical resistivity, $\rho(T)$, of SmRh$_2$ and SmIr$_2$, respectively, measured in zero magnetic field between 2 to 300 K. No noticeable differences were observed in the signal obtained during cooling or heating cycles. Both compounds exhibit metallic behavior with a positive temperature coefficient of resistivity ($d\rho/dT > 0$) over the entire temperature range. The residual resistivity ratios are relatively high, RRR = $\rho(300 K)$/$\rho(1.9 K)$ $\approx$ 9 and 10 for SmRh$_{2}$ and SmIr$_{2}$, respectively, respectively, despite the polycrystalline nature of the samples. 

An anomaly associated with the ferromagnetic transition is observed in $\rho(T)$. The transition temperatures, determined from the maxima of $d\rho/dT$, are 20.4 K for SmRh$_2$ and 35.5 K for SmIr$_2$. These values are consistent with the magnetic ordering temperatures obtained from susceptibility, Arrott plot, and heat-capacity measurements (discussed below). Furthermore, the field-dependent resistivity data [insets of Figs.~\ref{Fig5}(a) and (b)] reveal a systematic suppression of the resistive anomaly with increasing magnetic field. Both compounds exhibit magnetoresistance effects, as evidenced by the field-dependent changes in resistivity. However, these changes are weaker in SmIr$_2$ compared with SmRh$_2$, indicating a comparatively smaller influence of magnetic fields on its electronic transport properties.

Further insight into the magnetic ground state of SmRh$_2$ and SmIr$_2$ is obtained from specific-heat measurements. Figures~\ref{Fig6}(a) and (b) show the zero-field temperature dependence of the specific heat, $C_p(T)$, measured between 1.9 and 240 K for SmRh$_2$ and SmIr$_2$, respectively. At high temperatures, $C_p(T)$ approaches the Dulong–Petit limit, $3nR \approx 74.8$ J mol$^{-1}$ K$^{-1}$, where $n=3$ atoms per formula unit and and $R = 8.314$ J mol$^{-1}$ K$^{-1}$ is the universal gas constant. 

The upper insets of Figures~\ref{Fig6}(a) and (b) show the heat capacity $C_p(T)$ in the vicinity of the ferromagnetic transition. Measurements were performed using a large, single heat pulse ($\Delta T = 80\%$  of the base temperature) and subsequently reprocessed using the Single Slope post-processing method. Both compounds exhibit pronounced $\lambda$-type anomalies in $C_p(T)$, characteristic of second-order magnetic phase transitions and consistent with the ferromagnetic ordering observed in magnetization measurements. The Curie temperatures determined by this method are 21.5 K for SmRh$_2$ and 36.5 K for SmIr$_2$, respectively, and are in good agreement with the values obtained from other methods. The transition is progressively suppressed and shifts toward higher temperatures with increasing magnetic field. Such field-induced broadening and displacement of the transition are consistent with ferromagnetic ordering and provide further evidence for the magnetic ground state of the SmX$_2$ ($X$ = Rh and Ir) compounds.

The upturn in the low-temperature specific heat, observed in the bottom insets of Figs.~\ref{Fig6}(a) and (b), can be attributed to a Schottky-like contribution arising from crystal-field splitting of Sm$^{3+}$ levels. The origin of the additional anomaly near 4 K in SmRh$_2$ remains unresolved. Although a minor Sm$_2$O$_3$ impurity was considered as a possible origin, Sm$_2$O$_3$ is reported to show no magnetic ordering down to 2 K, with $\theta{\rm_{CW}}\approx-3.97$ K \cite{mitric2009magnetic}. Moreover, the 4 K anomaly shows no appreciable shift with applied magnetic field, making a magnetic transition associated with Sm$_2$O$_3$ unlikely.

To further characterize the magnetic ordering, the electronic and phononic contributions to the heat capacity were estimated by fitting the data in the paramagnetic region and extrapolating the fitted background to low temperatures. In the absence of a nonmagnetic isostructural reference compound, the total heat capacity was modeled as; $C_p(T)=\gamma T+C_D(T)$, where $\gamma$ is the Sommerfeld coefficient and $C_D(T)$ represents the phononic contribution. The Debye equation given as;
\begin{equation}
C_D(T) = 9nR\left(\frac{T}{\Theta_D}\right)^3
\int_0^{\Theta_D/T}
\frac{x^4 e^x}{(e^x-1)^2}\,dx,
\end{equation}
where $\Theta_D$ is the Debye temperature, $n$ is the number of atoms per formula unit, and $R$ is the gas constant. The resulting Debye temperatures ($\Theta_D$) are 237 K for SmRh$_2$ and 210 K for SmIr$_2$, while the corresponding Sommerfeld coefficients ($\gamma$) are 0.0026 and 0.0107 J mol$^{-1}$ K$^{-2}$, respectively. These Debye temperatures are comparable to those reported for the related Sm-based intermetallic compound SmIr$_3$ \cite{mondal2026long}. The fitted background was then subtracted from the experimental heat capacity to estimate the magnetic contribution, $C_{\mathrm{mag}}$. Integration of $C_{\mathrm{mag}}/T$ over the measured temperature range yields magnetic entropy values close to the theoretical free-ion value, $S_{\mathrm{mag}}=R\ln(2J+1)=R\ln6\approx1.79R$, for Sm$^{3+}$ ($J=5/2$). The corresponding magnetic entropy curves are shown in the insets of Fig.~\ref{Fig6}(a) and (b) for SmRh$_2$ and SmIr$_2$, respectively.The relatively small differences from the theoretical value may arise from crystal-field effects, incomplete entropy recovery within the measured temperature range, and uncertainties in separating the magnetic and nonmagnetic contributions to the heat capacity in the absence of a nonmagnetic reference material.

\begin{figure} 
\centering
\includegraphics[width=0.85\linewidth]{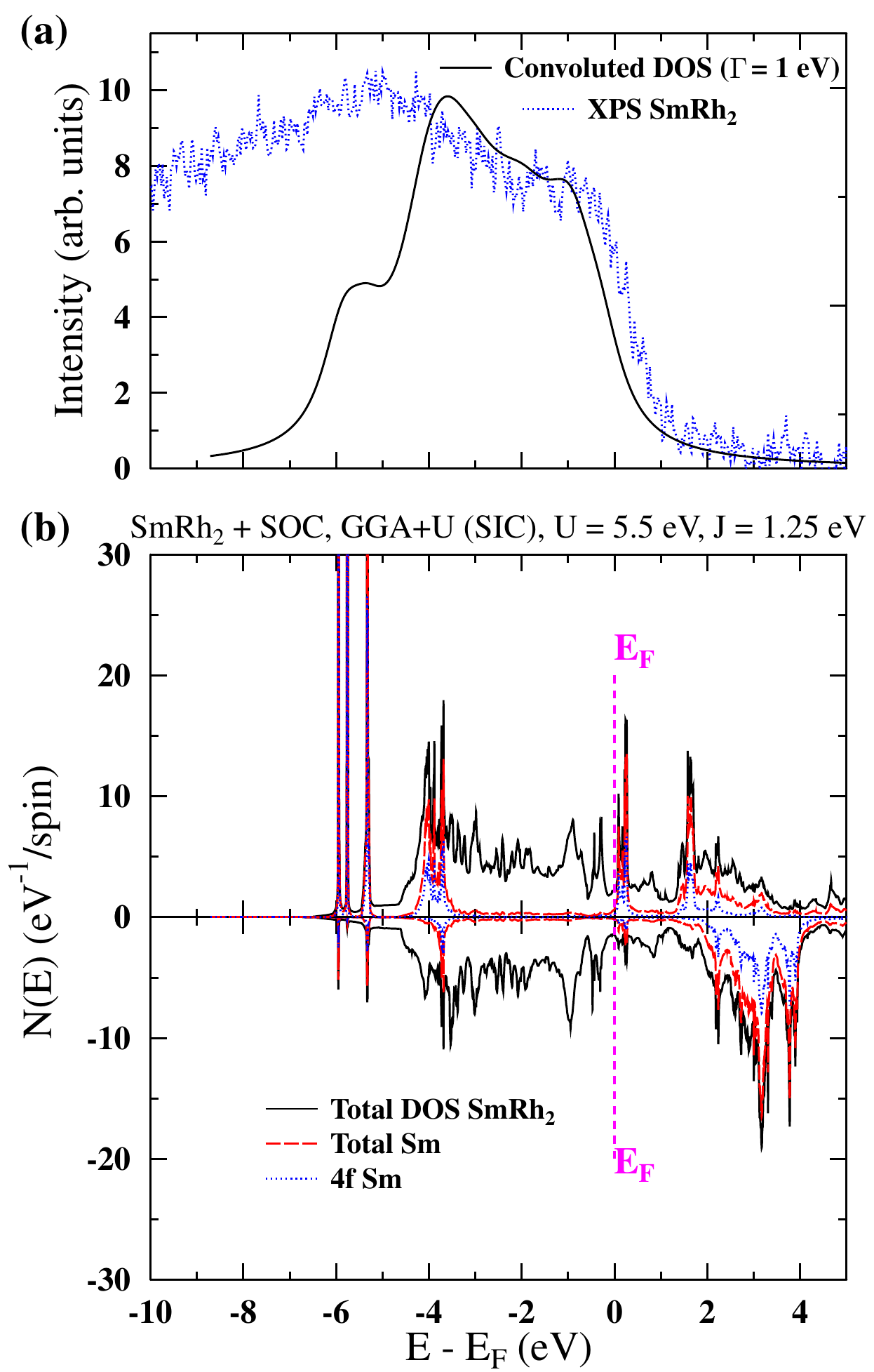}
	\caption{\label{smrh2-dos} Density of states of SmRh$_2$: (a) total DOS convoluted with lorentzian (FWHM $\Gamma = 1$ eV and the Fermi-Dirac distribution ($T = 300$ K) compared to the measured XPS spectrum; (b) spin-polarized DOS with the Sm partial densities of states.}
\end{figure}

\begin{figure} 
\centering
\includegraphics[width=0.85\linewidth]{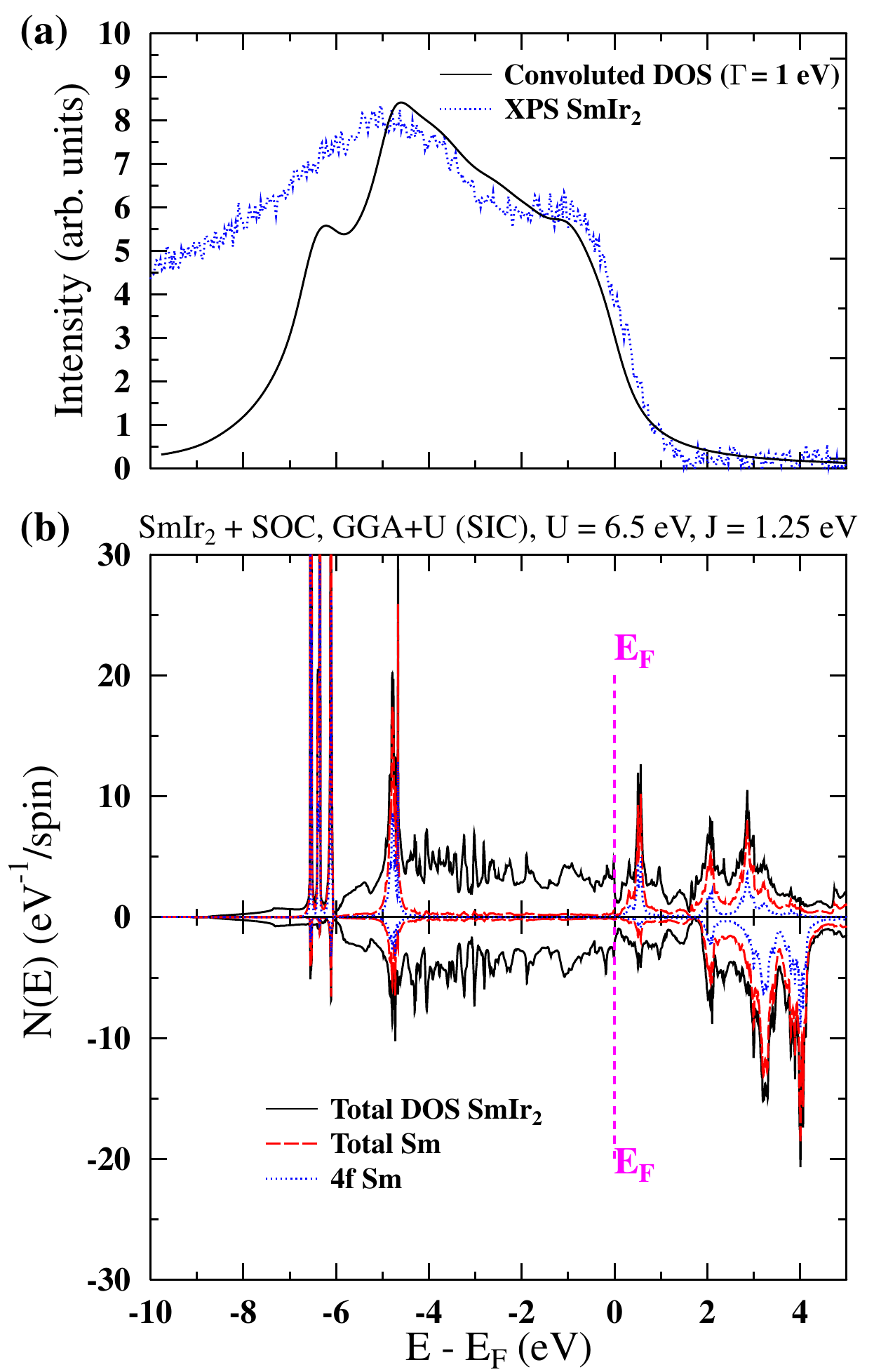}
	\caption{\label{smir2-dos} Density of states of SmIr$_2$: (a) total DOS convoluted with lorentzian (FWHM $\Gamma = 1$ eV and the Fermi-Dirac distribution ($T = 300$ K) compared to the measured XPS spectrum; (b) spin-polarized DOS with the Sm partial densities of states.}
\end{figure}

\begin{figure}[t]
\centering
\includegraphics[width=0.85\linewidth]{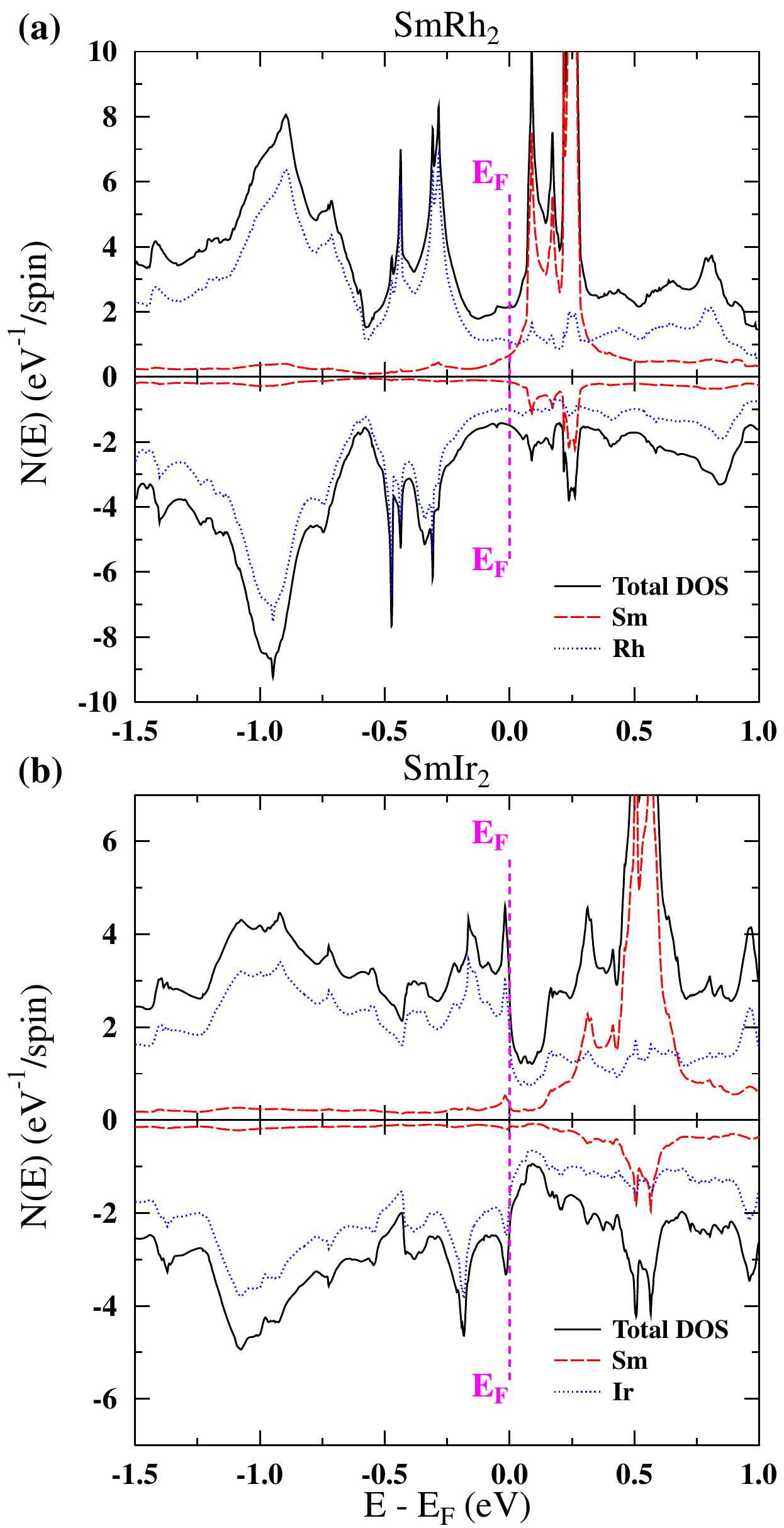}
	\caption{\label{smx2-dos-zoom} DOS near the Fermi level in SmRh$_2$ (panel a) and SmIr$_2$ (panel b).}
\end{figure}

\subsection{Electronic structure}

Theoretical calculations of the electronic structure were performed for pyrochlore lattice structured C15 Laves phases SmX$_2$ (X = Rh, Ir) using the GGA$+$U method with two double-counting schemes, namely self-interaction correction (SIC) method~\cite{SIC_Anisimov} and the around mean field (AMF) method \cite{AMF_Czyzyk}. The values of the Hubbard U and the on-site Hund's exchange J parameters were varied in the typical range~\cite{Mazin2003} of U = 5 - 7 eV and J = 0 - 1.25 eV. The calculations were performed assuming the ferromagnetic phase. The AMF method, which is generally expected to be suited for less-correlated materials, yielded very small spin magnetic moments, whereas most solutions obtained for the SIC method gave spin magnetic moments of the order of 4 - 5 $\mu_B$, close to the value expected for a Sm$^{3+}$ ion. Taking that into account, further computations were performed using the SIC scheme, which is better suited for more strongly correlated materials. As a next step, the calculated densities of states, discussed below, were compared to the experimental XPS measurements. Although the resolution of the measurement was of the order of 1 eV, it helped to choose the most reliable values to model the SmX$_2$ systems. Using the calculated magnetic moments and densities of states we arrived at a conclusion that the best parameters are $U = 5.5$ eV for SmRh$_2$, $U = 6.5$ eV for SmIr$_2$ and $J = 1.25$ eV for both compounds. For these values, the calculated Sm spin and orbital magnetic moments are $m_{spin} = 4.07$ $\mu_B$, $m_{orb} = -3.31$ $\mu_B$ (X = Rh) and  $m_{spin} = 3.64$ $\mu_B$, $m_{orb} = -3.12$ $\mu_B$ (X = Ir). The resulting magnetic moment of Sm is 0.76 $\mu_B$ and 0.52 $\mu_B$ for Rh and Ir compound, respectively.
These values demonstrate the strong compensation between the spin and orbital contributions characteristic of Sm ions. Their magnitude is comparable to the effective moments obtained from the modified Curie–Weiss analysis, although the comparison should be regarded as qualitative because the DFT values represent static ordered moments, whereas the Curie–Weiss effective moments characterize paramagnetic moment fluctuations.
For the selected U and J values, the total magnetization per formula unit is equal to the magnetic moment of Sm atoms, with a negligible contribution from the remaining volume of the unit cell. These value are larger than the measured magnetization, which is about 0.33 $\mu_B/f.u.$ for both compounds.

The complete tables containing the calculated magnetic moments as a function of $U$ and $J$ are included in the SM~\cite{suppl}. It can be seen from these tables that the on-site Hund's exchange parameter $J$, rather than the Hubbard $U$ term, primarily controls the net magnetic moment in these materials. In the large-$J$ limit ($J = 1.25$ eV), the calculations explain the experimental observation of a larger effective magnetic moment of Sm in the Rh compound compared to the Ir compound. It can also be noted that, for the Rh compound, metastable solutions with $J = 0.50$ eV were obtained, exhibiting a quenched spin magnetic moment.

Moving now to the calculated density of state (DOS) functions, Fig.~\ref{smrh2-dos} and Fig.~\ref{smir2-dos} show the DOS of SmRh$_2$ and SmIr$_2$, respectably, (in bottom panels) with the XPS spectrum compared to the DOS function convoluted with the Lorentzian (FWHM = 1 eV). It is important to note that the calculations correspond to the ferromagnetic state, which develops below $T_c$, whereas the measurements were performed at room temperature. As a consequence, we may expect modifications of the DOS curve in the polarized DOS regions, i.e., below -5 eV. The agreement in the SmIr$_2$ case is better, indicating that the SmRh$_2$ case is more difficult to describe using the GGA+$U$ approach. The worse agreement observed in the SmRh$_2$ case may also result from a small energy shift in the experimental XPS results.

\begin{figure}[t]
\centering
\includegraphics[width=0.85\linewidth]{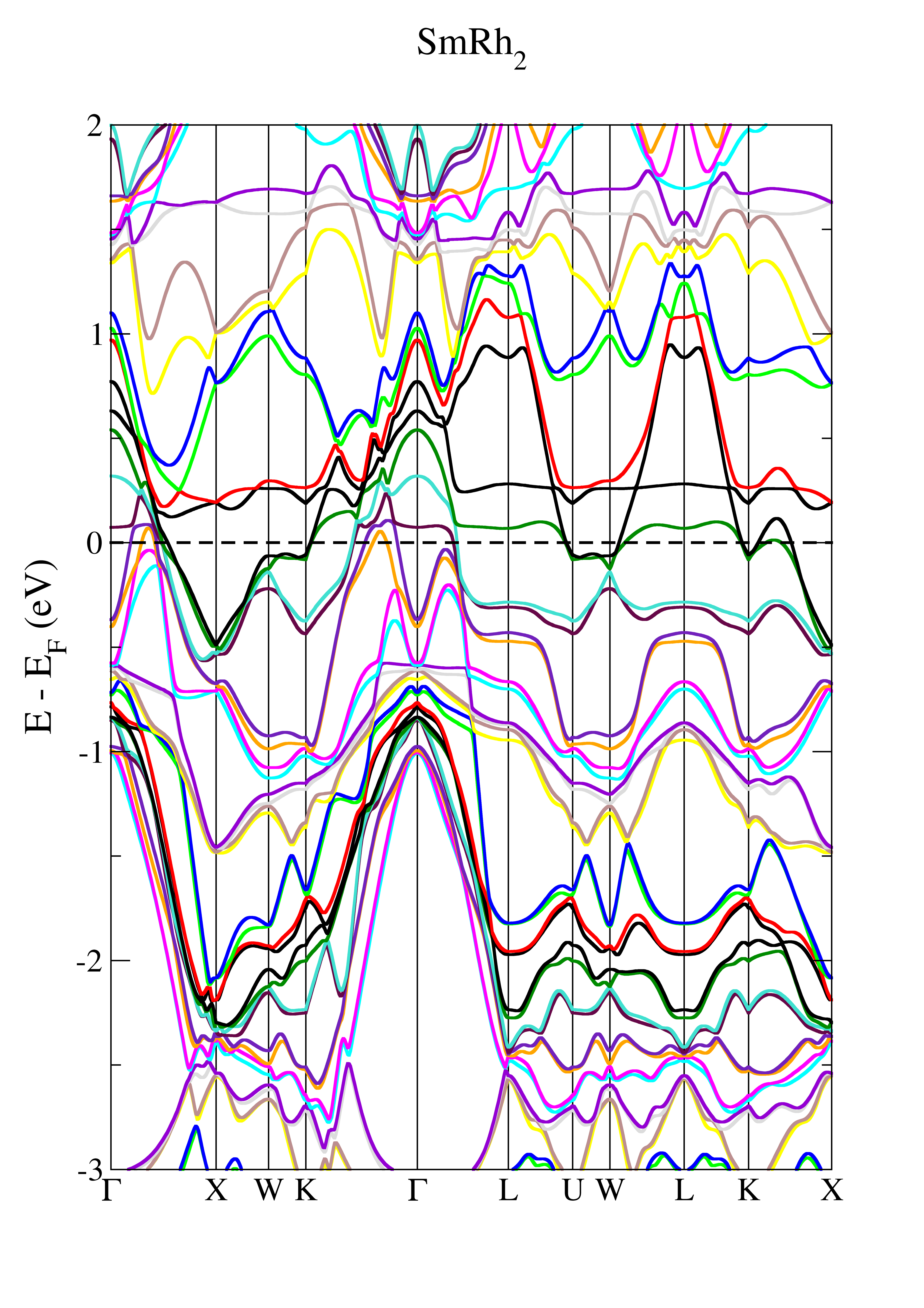}
	\caption{\label{smrh2-bands} Electronic dispersion relations in SmRh$_2$. }
\end{figure}

\begin{figure}[t]
\centering
\includegraphics[width=0.85\linewidth]{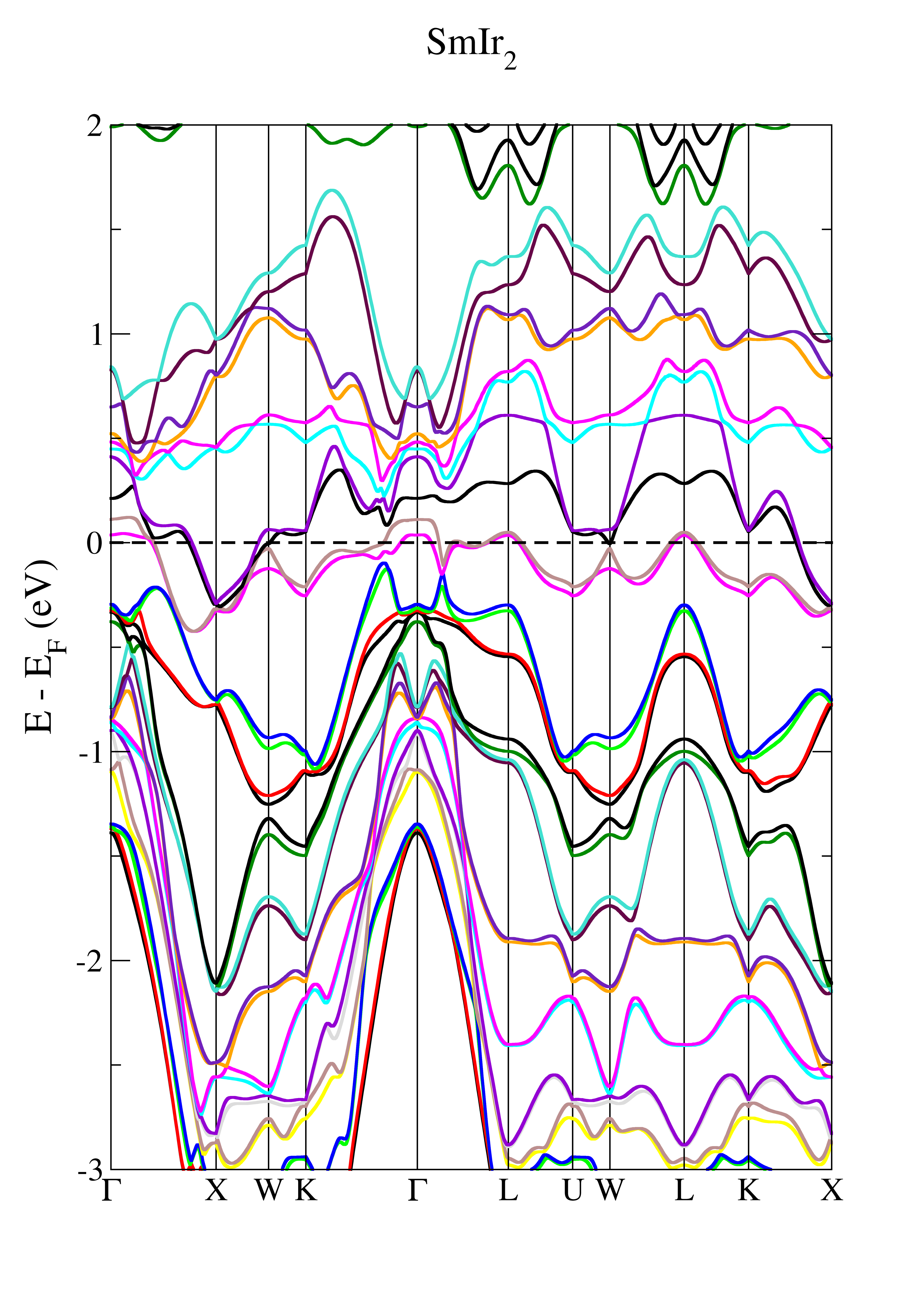}
	\caption{\label{smir2-bands} Electronic dispersion relations in SmIr$_2$.}
\end{figure}

\begin{figure*}[t]
\centering
\includegraphics[width=0.7\linewidth]{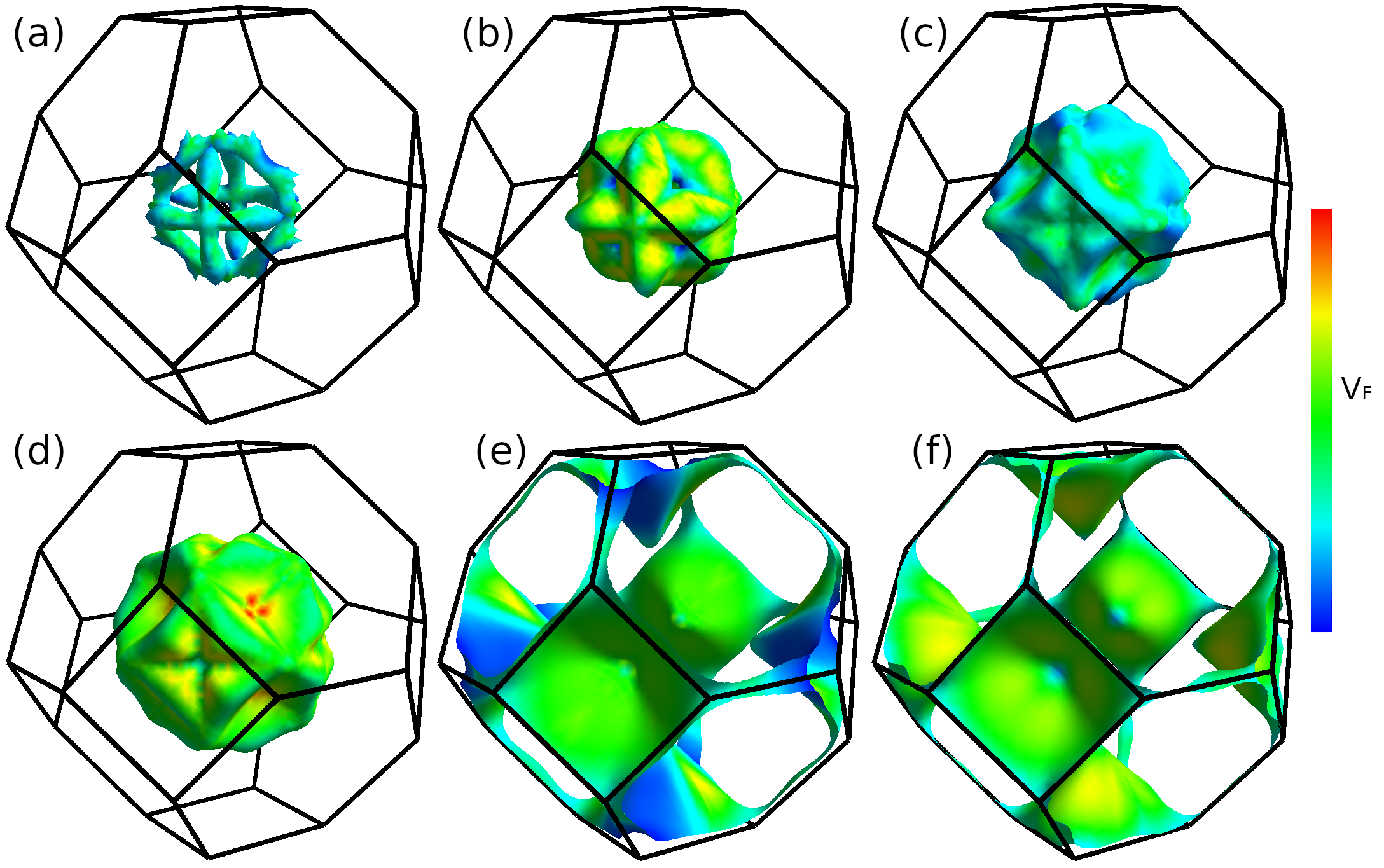}
	\caption{\label{smrh-fs} Fermi surface of SmRh$_2$.}
\end{figure*}

\begin{figure*}[t]
\centering
\includegraphics[width= 0.9\linewidth]{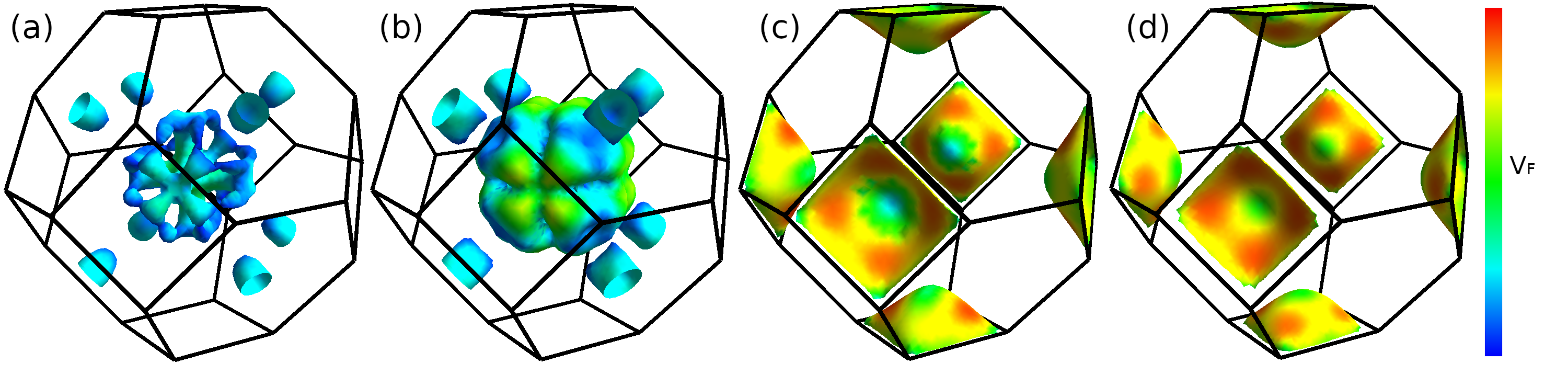}
	\caption{\label{smir-fs} Fermi surface of SmIr$_2$.}
\end{figure*}

The densities of states in the vicinity of the Fermi level for both compounds are shown in Fig.~\ref{smx2-dos-zoom}(a) and (b) for SmRh$_{2}$ and SmIr$_{2}$, respectably. We can notice a substantial difference between the two compounds, as for the Rh case the Fermi level is in a local DOS valley, whereas for the Ir case it is on a decreasing slope of a $N(E)$ maximum. Near $E_F$, the dominating contribution to the electronic structure comes from the $d$ orbitals of transition metal elements, with a minor contribution from Sm states. Above the Fermi level, the empty $4f$ states form a large and spin-polarized peak.

The calculated density of states at the Fermi level is appreciably larger in SmIr$_2$, $N(E_F)=5.05$ eV$^{-1}$ per unit cell, than in SmRh$_2$, where $N(E_F)=3.66$ eV$^{-1}$ per unit cell. The resulting DOS ratio, $N^{\mathrm{Ir}}(E_F)/N^{\mathrm{Rh}}(E_F)\simeq 1.38$, follows the same trend as the Curie temperatures, for which $T_C^{\mathrm{Ir}}/T_C^{\mathrm{Rh}}\simeq 1.71$. 

The Curie temperature is determined by both the strength of the intersite exchange interactions and the angular momentum of the localized magnetic ions. In the present case, however, the magnetic ion is Sm in both compounds, so that the corresponding atomic angular-momentum factor is expected to be similar. Moreover, the small net Sm magnetic moment results from a strong cancellation between the spin and orbital contributions and therefore should not be directly identified with the moment scale entering the exchange energy. For a fixed rare-earth ion, differences in the magnetic ordering temperature can thus be related primarily to differences in the effective intersite exchange interactions. Within the framework of indirect exchange (RKKY) interactions, the magnetic ordering temperature is expected to scale with the effective exchange interaction, $T_C \propto J_{\mathrm{ex}}$, where $J_{\mathrm{ex}}$ is determined by the coupling between the localized $4f$ moments and the conduction electrons~\cite{jensen1991rare}. 
In the simplest approximation, the RKKY interaction is proportional to the square of the $4f$--conduction electron exchange coupling and to the conduction-electron susceptibility, $J_{\mathrm{ex}} \propto J_{cf}^{2}\chi(\mathbf{q})$. 
For a free-electron-like metal, the susceptibility is approximately proportional to the density of states at the Fermi level, $\chi(\mathbf{q} \rightarrow 0)\propto N(E_F)$, leading to the qualitative expectation that stronger exchange interactions may accompany a larger $N(E_F)$. 
In the present case, the calculated density of states at the Fermi level is significantly larger for SmIr$_2$ than for SmRh$_2$. Although the density of states alone does not determine the magnetic ordering temperature, the enhanced $N(E_F)$ of SmIr$_2$ is consistent with its substantially higher Curie temperature ($36.5$ K compared with $21.3$ K for SmRh$_2$), suggesting that the larger density of itinerant states may contribute to stronger indirect exchange interactions in the Ir compound and provides qualitative support for the observed trend in $T_C$.

The calculated electronic dispersion relations are shown in Fig.~\ref{smrh2-bands} and Fig.~\ref{smir2-bands}. Due to the included spin-orbit coupling (SOC), the band structure plots contain contributions from both the minority and majority spin channels. Relatively flat bands are observed in the calculated electronic structure, and these features are more pronounced for SmRh$_2$. Although the crystal structures contain pyrochlore lattices, the observed flat bands are formed due to the highly locallized, atomic-like Sm 4\textit{f} states \cite{Checkelsky2024}. Symmetry-protected band crossings and degeneracy at the $X$ point can be seen as well. The Fermi level crosses six bands in the SmRh$_{2}$, and four bands in the SmIr$_{2}$ compound. The corresponding Fermi surface sheets are shown in Fig.~\ref{smrh-fs} and Fig.~\ref{smir-fs}. For SmRh$_{2}$, the fermi surface consists of four $\Gamma$-centered electron-like pockets [Fig.~\ref{smrh-fs}(a-d)] and two $X$-centered hole-like sheets [Fig.~\ref{smrh-fs}(e-f)]. Similar hole-like pieces are seen for SmIr$_{2}$ [Fig.~\ref{smir-fs}(c-d)], whereas the $\Gamma$-centered electron-like pieces [Fig.~\ref{smir-fs}(a-b)] contain additional hole-like pockets developed around the L points. As expected based on the crystal structure of these materials, the Fermi surface has a three-dimensional character.

\section{Conclusions}
Polycrystalline SmRh$_{2}$ and SmIr$_{2}$ were synthesized by two-step conventional solid-state method and systematically characterized to investigate their structural, magnetic, electrical transport, thermal and electronic properties. Room temperature powder XRD confirms that both compounds crystallize in the pyrochlore-lattice structured C15 Laves phase (space group $Fd\bar{3}m$), with lattice parameters $a = 7.5365(5)$ and $a = 7.5748(1)$ \AA for SmRh$_{2}$ and SmIr$_{2}$ compounds, respectively. Magnetic measurements reveal ferromagnetic ordering in SmRh$_{2}$ and SmIr$_{2}$ at ordering temperature T$_C$ = 21.3 K and 36.5 K, respectively, corroborated by pronounced anomalies in the heat-capacity data. Above T$_C$, the inverse magnetic susceptibility, $\chi^{-1}$(T), follows a modified Curie-Weiss behavior, giving a positive Curie-Weiss temperature $\theta_{CW}$ for both compounds. The extracted effective magnetic moments $\mu_{eff}$ = 0.77(4) and 0.56(5) $\mu_{B}$/f.u., respectively, are comparable with the expected value for trivalent Sm$^{3+}$ ion. The nonlinear behavior observed at higher temperatures is characteristic of Sm-based compounds and can be attributed to their unique electronic and magnetic properties. Electrical resistivity exhibits metallic behavior over the entire temperature range, with distinct anomalies in both $\rho$(T) and d$\rho$/dT at the magnetic ordering temperature. 
The electronic band structure calculations and XPS measurements allowed to obtain the parameters for the GGA+$U$ density functional modeling: Hubbard $U=6.50$ eV (SmIr$_2$) and 5.50 eV (SmRh$_2$), and an on-site Hund's exchange parameter $J = 1.25$ eV. 4f electronic states of Sm are split and located either below -4 eV or above $E_F$ and have a minor contribution to the Fermi surface of the material, which is mainly formed from the $d$ orbitals of Rh and Ir. The calculated  orbital and spin magnetic moments are opposite in both SmX$_2$ materials, leading to a partial cancellation:
$m_{spin} = 4.07$ $\mu_B$, $m_{orb} = -3.31$ $\mu_B$ (X = Rh) and $m_{spin} = 3.64$ $\mu_B$, $m_{orb} = -3.12$ $\mu_B$ (X = Ir), and are consistent with the measured magnetic properties. The larger density of states at the Fermi level in SmIr$_2$ is consistent with its higher $T_C$ and suggests that the difference in the magnetic ordering temperatures is associated with differences in the effective intersite exchange interactions within the framework of the RKKY mechanism.
The Fermi surface of both materials is quite complex showing a three-dimensional multiband character.
Overall, SmRh$_2$ and SmIr$_2$ are ferromagnetic C15 Laves-phase intermetallics in which magnetic coupling between the localized Sm $4f$ moments and the Rh $4d$ or Ir $5d$ electronic states, together with the resulting intersite magnetic interactions, stabilizes long-range magnetic order. These C15 Laves-phase compounds provide a valuable platform for comparing 4d and 5d-based systems and for assessing the influence of enhanced spin-orbit coupling on magnetic properties. Neutron diffraction, which is challenging because of the strong neutron absorption of natural Sm, together with single-crystal investigations, would be highly valuable for determining the microscopic magnetic structure and magnetic anisotropy of these compounds.

\section{Acknowledgments} 
The work conducted at Gdańsk University of Technology was supported by the OPUS-23 NCN project, grant No. 2022/45/B/ST5/03916. The work conducted at Princeton University was supported by the U.S. Department of Energy, Office of Science, National Quantum Information Science Research Centers, Co-design Center for Quantum Advantage (C2QA) under grant DE-SC0012704. We gratefully acknowledge Polish high-performance computing infrastructure PLGrid (HPC Center: ACK Cyfronet AGH) for providing computer facilities and support within computational grant no. PLG/2026/019296.

\section{Data Availability} 
The data are available from the authors upon reasonable request.

\newpage
\bibliography{Ref}

\clearpage

\onecolumngrid  

\begin{center}
    {\LARGE \textbf{Supplementary Material}} \\
    \vspace{15pt}
    {\Large \textbf{Magnetic and Electronic Properties of ferromagnetic C15 Laves phases SmX$_{2}$ (X = Rh, Ir) with a Pyrochlore Lattice}} \\
\end{center}

\vspace{10pt}


\setcounter{figure}{0} 

\renewcommand{\thefigure}{S\arabic{figure}}  

\setcounter{table}{0} 

\renewcommand{\thetable}{S\arabic{table}}  


The Supplemental Material contains the experimentally determined lattice parameters and Rietveld refinement reliability factors, presented in Table \ref{tbl: parameters}. It also includes the calculated magnetic properties of both SmRh$_{2}$ and SmIr$_{2}$ obtained from density functional theory (DFT) calculations, as listed in Tables \ref{tab:smrh2_magnetic_moments} and \ref{tab:smir2_magnetic_moments}.

\begin{table}[htbp!]
\caption{Refined unit cell parameters and and fit reliability factors for SmRh$_{2}$ and SmIr$_{2}$, respectively.}
\label{tbl: parameters}
\setlength{\tabcolsep}{15pt}
\begin{center}
\begin{tabular} {ccc}
\hline
\hline
Compound & SmRh$_{2}$ & SmIr$_{2}$\\ 
\hline
\\[0.1ex]
Space group & \multicolumn{2}{c}{Fd$\bar{3}$m (No.~227)} \\ 
Pearson symbol & \multicolumn{2}{c}{cF24} \\
\\[0.1ex]
a = b = c (\AA) & 7.5365(5) & 7.5748(1)  \\
$V_{cell}$ (\AA$^{3}$) &  428.07(4) &  434.62(5) \\
Molar mass (g mol$^{-1}$) & 356.18 & 534.80 \\
Number of f.u. per cell, Z& 3 & 3 \\
\\[0.1ex]
Fit reliability factors: & &\\
$R_{p}$ (\%) &16.6 &12.26\\
$R_{wp}$ (\%) & 21.8 &16.3 \\
$R_{expt}$ (\%) & 9.6  &11.4 \\
GOF & 2.3 &1.4\\
\hline
\hline
\end{tabular}
\par\medskip\footnotesize
\end{center}
\end{table}

\begin{figure}[ht]
\centering
\includegraphics[width=1.0\linewidth]{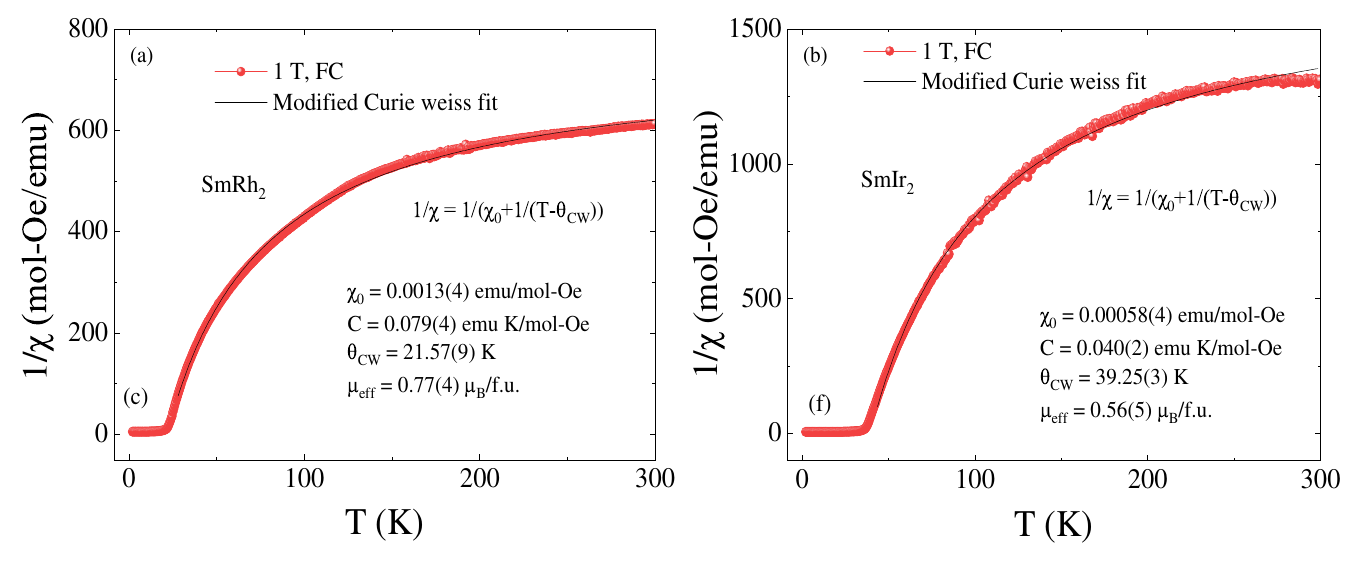}
\caption{\label{suppl_Fig1} The inverse susceptibility $\chi^{-1}$(T) fitted using the modified Curie-Weiss law.}
\end{figure}

\begin{table}[htbp]
\centering
\caption{Calculated magnetic properties of SmIr$_2$ as a function of the Hubbard $U$ and on-site Hund's exchange $J$ parameters. Magnetic moments are given in units of $\mu_{\mathrm{B}}$.}
\label{tab:smir2_magnetic_moments}
\begin{tabular}{cccccc}
\hline
$U$ (eV) & $J$ (eV) &
$m_{\mathrm{spin}}^{\mathrm{Sm}}$ &
$m_{\mathrm{orb}}^{\mathrm{Sm}}$ &
$m_{\mathrm{spin}}^{\mathrm{Sm}}+m_{\mathrm{orb}}^{\mathrm{Sm}}$ &
$m_{\mathrm{tot}}^{\mathrm{f.u.}}$ \\
\hline
4.50 & 0.25 & 5.09 & -2.32 & 2.77 & 2.73 \\
\hline
5.00 & 0.25 & 5.05 & -2.48 & 2.56 & 2.54 \\
5.00 & 0.50 & 5.02 & -2.71 & 2.31 & 2.28 \\
5.00 & 0.75 & 4.97 & -2.96 & 2.01 & 1.99 \\
5.00 & 1.00 & 4.65 & -3.26 & 1.40 & 1.34 \\
5.00 & 1.25 & 3.60 & -2.89 & 0.71 & 0.66 \\
\hline
5.50 & 0.25 & 5.03 & -2.50 & 2.53 & 2.51 \\
5.50 & 0.50 & 5.00 & -2.73 & 2.27 & 2.26 \\
5.50 & 0.75 & 4.94 & -2.97 & 1.97 & 1.96 \\
5.50 & 1.00 & 4.61 & -3.57 & 1.03 & 1.03 \\
5.50 & 1.25 & 4.05 & -3.31 & 0.75 & 0.73 \\
\hline
6.00 & 0.25 & 5.01 & -2.51 & 2.50 & 2.50 \\
6.00 & 0.50 & 4.99 & -2.75 & 2.24 & 2.24 \\
6.00 & 0.75 & 4.93 & -2.99 & 1.94 & 1.94 \\
6.00 & 1.00 & 4.42 & -3.09 & 1.33 & 1.34 \\
6.00 & 1.25 & 3.63 & -3.08 & 0.55 & 0.54 \\
\hline
6.50 & 0.25 & 5.00 & -2.52 & 2.48 & 2.48 \\
6.50 & 0.50 & 4.98 & -2.76 & 2.22 & 2.22 \\
6.50 & 0.75 & 4.92 & -3.00 & 1.92 & 1.93 \\
6.50 & 1.00 & 4.42 & -3.11 & 1.31 & 1.32 \\
6.50 & 1.25 & 3.64 & -3.12 & 0.52 & 0.52 \\
\hline
7.00 & 0.00 & 5.02 & -2.15 & 2.87 & 2.87 \\
7.00 & 0.25 & 5.00 & -2.53 & 2.47 & 2.47 \\
7.00 & 0.50 & 4.97 & -2.77 & 2.20 & 2.21 \\
7.00 & 0.75 & 4.92 & -3.01 & 1.91 & 1.92 \\
7.00 & 1.00 & 4.57 & -3.64 & 0.93 & 0.95 \\
7.00 & 1.25 & 3.64 & -3.15 & 0.50 & 0.51 \\
\hline
\end{tabular}
\end{table}

\begin{table}[htbp]
\centering
\caption{Calculated magnetic properties of SmRh$_2$ as a function of the Hubbard $U$ and on-site Hund's exchange $J$ parameters. Magnetic moments are given in units of $\mu_{\mathrm{B}}$.}
\label{tab:smrh2_magnetic_moments}
\begin{tabular}{cccccc}
\hline
$U$ (eV) & $J$ (eV) &
$m_{\mathrm{spin}}^{\mathrm{Sm}}$ &
$m_{\mathrm{orb}}^{\mathrm{Sm}}$ &
$m_{\mathrm{spin}}^{\mathrm{Sm}}+m_{\mathrm{orb}}^{\mathrm{Sm}}$ &
$m_{\mathrm{tot}}^{\mathrm{f.u.}}$ \\
\hline
4.50 & 0.50 & -0.01 &  1.11 & 1.10 & 1.10 \\
4.50 & 0.75 &  5.01 & -2.92 & 2.09 & 2.07 \\
4.50 & 1.00 &  4.65 & -3.48 & 1.17 & 1.16 \\
\hline
5.00 & 0.50 & -0.02 &  1.13 & 1.11 & 1.11 \\
5.00 & 0.75 &  4.96 & -2.92 & 2.04 & 2.02 \\
5.00 & 1.00 &  4.63 & -3.53 & 1.10 & 1.09 \\
5.00 & 1.25 &  4.05 & -3.21 & 0.84 & 0.84 \\
\hline
5.50 & 0.50 & -0.03 &  1.14 & 1.11 & 1.12 \\
5.50 & 0.75 &  4.94 & -2.94 & 1.99 & 1.99 \\
5.50 & 1.00 &  4.61 & -3.57 & 1.04 & 1.04 \\
5.50 & 1.25 &  4.07 & -3.31 & 0.76 & 0.76 \\
\hline
6.00 & 0.25 &  5.04 & -3.58 & 1.46 & 1.44 \\
6.00 & 0.50 & -0.03 &  1.15 & 1.12 & 1.12 \\
6.00 & 0.75 &  4.92 & -2.96 & 1.96 & 1.96 \\
6.00 & 1.00 &  4.59 & -3.60 & 0.99 & 1.00 \\
6.00 & 1.25 &  4.08 & -3.37 & 0.71 & 0.72 \\
\hline
6.50 & 0.25 &  5.00 & -3.71 & 1.30 & 1.29 \\
6.50 & 0.50 & -0.04 &  1.16 & 1.12 & 1.12 \\
6.50 & 0.75 &  4.91 & -2.98 & 1.93 & 1.94 \\
6.50 & 1.00 &  4.58 & -3.62 & 0.96 & 0.98 \\
6.50 & 1.25 &  4.08 & -3.39 & 0.68 & 0.70 \\
\hline
7.00 & 0.25 & 4.99 & -3.76 & 1.22 & 1.22 \\
7.00 & 0.50 & 4.95 & -3.76 & 1.19 & 1.19 \\
7.00 & 0.75 & 4.85 & -3.74 & 1.11 & 1.12 \\
7.00 & 1.00 & 4.58 & -3.64 & 0.94 & 0.96 \\
7.00 & 1.25 & 4.08 & -3.41 & 0.67 & 0.69 \\
\hline
\end{tabular}
\end{table}

\end{document}